\documentclass[aps,prb]{revtex4-2}
\usepackage{bm}
\usepackage{amsmath}
\usepackage{color}
\usepackage{amssymb}
\usepackage[shortlabels]{enumitem}
\usepackage{graphicx}
\usepackage[colorlinks=true,linkcolor=blue,citecolor=blue]{hyperref}
\usepackage{subcaption}
\usepackage{caption}
\usepackage{physics}
\DeclareMathAlphabet{\mathbbmsl}{U}{bbm}{m}{sl}
\makeatletter
\newsavebox{\@brx}
\newcommand{\llangle}[1][]{\savebox{\@brx}{\(\m@th{#1\langle}\)}%
    \mathopen{\copy\@brx\kern-0.5\wd\@brx\usebox{\@brx}}}
\newcommand{\rrangle}[1][]{\savebox{\@brx}{\(\m@th{#1\rangle}\)}%
    \mathclose{\copy\@brx\kern-0.5\wd\@brx\usebox{\@brx}}}
\makeatother

\def\bc{\begin{center}}
\def\ec{\end{center}}

\def\beq{\begin{equation}}
\def\eeq{\end{equation}}

\def\bc{{\bf c}}

\begin{document}
\draft
\title{One-dimensional superfluidity of dark dipolar excitons in a double layer of tilted Semi-Dirac materials}

\author{Teresa Lee$^{1,2}$, Godfrey Gumbs$^{1,2}$, and Oleg L. Berman$^{1,3}$}
\address{$^{1}$The Graduate School and University Center, The City University of New York, New York, NY 10016, USA}
\address{$^2$Department of Physics, Hunter College, City University of New York, 695 Park Avenue, New York,  NY 10065 USA}
\address{$^{3}$New York City College of Technology, 300 Jay Street, Brooklyn, NY 11201, USA}

\date{\today}
\begin{abstract}
We investigated one-dimensional (1D) superfluid flow of a dilute gas of weakly interacting dark dipolar excitons in double-layer tilted semi-Dirac materials (TSDMs). Electrons and holes reside in a pair of TSDM monolayers separated by an insulating spacer with dielectric constant $\epsilon$ and interlayer separation $D$. We calculated the exciton binding energy as a function of the interlayer separation and the difference between the in-plane  coordinate $x$ for an electron and a hole. Neglecting exciton motion along the x direction, we consider superfluid transport of dark dipolar excitons along the $y$ direction and describe the exciton gas within the Bogoliubov mean-field approximation. We calculated the sound velocity as a function of the exciton density at chosen interlayer separation and as a function of the interlayer separation at chosen density. We also determined the corresponding dependencies of the mean-field critical temperature of superfluidity on the exciton density and interlayer separation. Our results provide a theoretical framework for exploring how interlayer spacing and exciton density influence collective excitations and superfluidity in double-layer TSDM systems.
\end{abstract}
\date{\today}
\maketitle
\medskip
\medskip
\noindent
{\bf Corresponding author}:\ \  Teresa Lee; Teresa.Lee80@login.cuny.edu

\section{Introduction}
\label{sec1}
Dipolar, or spatially indirect excitons, which are the bound states of spatially separated electrons and holes, were considered in the number of theoretical and experimental studies. The systems of dipolar excitons can be formed in the semiconductor coupled quantum wells (CQWs) or in double layers of two-dimensional (2D) materials. The Bose-Einstein condensation (BEC) and superfluidity of dipolar excitons have been studied in Refs. ~\cite{Lozovik1,Lozovik2,Littlewood3,Snoke4,Butov5,Eisenstein6}. The experimental and theoretical works on the BEC and superfluidity of dipolar excitons have been reviewed in details in Ref.~\cite{Snoke7}. The superfluidity of dipolar excitons can appear in both the BEC regime and the Bardeen-Cooper-Schrieffer (BCS) crossover regime ~\cite{Neilson8}. Due to the large excitonic binding energies in these materials, the superfluidity of dipolar excitons in the double layers of transition metal dichalcogenides (TMDCs)~\cite{Fogler9,MacDonald10,Berman11,Berman12,Neilson13} and double-layer phosphorene~\cite{Berman14,Peeters15} was analyzed.

\medskip
\par

The dipolar excitons in double layers of 2D materials can be created by applying a strong electric field perpendicular to the layers. This electric field leads to the separation of electrons and holes into different layers. The lifetime of dipolar excitons double layers is much greater than for direct excitons in monolayers because the recombination of electrons and holes in double layers is suppressed by the dielectric barrier between them~\cite{Miller16}. In some 2D materials, a mismatch in momentum space between the minimum of the conduction band and the maximum of the valence band occurs. The excitons in double layers of such materials cannot decay only via photon emission due to momentum conservation. And the excitons in the layers with the mismatch in momentum space between the minimum of the conduction band and the maximum of the valence bandwidth are referred to as ``dark excitons''~\cite{Heinz17,Robert18,Malic19,Jiang20,Tang21}. Dark excitons decay must involve exciton-phonon interaction. Therefore, dark excitons are characterized by a much longer lifetime than bright excitons~\cite{Malic19,Jiang20,Tang21}, which leads to the dark exciton condensates and superfluids having a longer lifetime than the condensates and the superfluids of the bright excitons. Dark excitons have been investigated experimentally in the monolayers with the energy band structure characterized by massive anisotropic tilted Dirac bands~\cite{Grosso22,Grosso23,Grosso24}. A BEC of long-lived dark-spin states of dipolar excitons was observed in GaAs/AlGaAs coupled quantum wells~\cite{MazurPNAS}. The superfluidity of indirect momentum space dark dipolar excitons in a double layer with anisotropic tilted semi-Dirac bands was predicted in Ref.~\cite{Arafat25}.
\medskip
\par

In this paper, we study superfluidity of dark dipolar excitons in double layers of tilted semi-Dirac materials (TSDMs). The dipolar excitons in the semi-Dirac materials are formed by semi-Dirac fermions, which are characterized by the energy dispersion being linear in one momentum direction $k_y$ and quadratic in the orthogonal direction $k_x$~\cite{Pickett26,Pickett27,Kim28,Yan29,Shao30,Yurov31}. It was discovered that the three slab of $\mathrm{VO_2}$ confined within $\mathrm{TiO_{2}}$ possesses the band structure where the gap opens linearly in one direction and quadratically in the perpendicular direction~\cite{Pickett32}. In the TSDMs due to the anisotropy of the energy bands, at small momenta the velocity of the carriers at the small momenta in the $x$ direction is negligibly small compared to the $y$ direction. Therefore, we consider the motion of the dark dipolar excitons only in the $y$ direction neglecting their motion in $x$ direction. We have obtained and analyzed the dark dipolar exciton binding energy, and calculated the sound velocity and the mean-field critical temperature of the superfluidity for dilute system of the dark dipolar excitons in double layers of TSDMs.

\medskip
\par

The rest of this paper is arranged in the following way. In Sec.~II,  we obtain the eigenfunctions and eigenenergies of the model Hamiltonian for gapped TSDM. In Sec.~III, we have calculated the eigenfunctions, energies, and binding energy for a dark dipolar exciton in the double layer of the TSDM. The energy spectrum of collective excitations and the sound velocity for the dilute system of dipolar excitons in the TSDM double layers has been obtained in Sec.~IV. The study of the superfluidity in the dilute system of dark dipolar excitons in the double layer of TSDM is presented in Sec.~V. Sec.~VI contains the discussion of our results and our concluding remarks.
\medskip
\par

\author{}
\maketitle

\section{Hamiltonian}

We begin with the Hamiltonian of a 2D tilted semi-Dirac material (TSDM) given by \cite{Yurov31,CX} with the additional term of $\Delta \hat{\Sigma}_{z}^{(2)}$ to induce a band gap. Here, $\hat{\Sigma}_{z}^{(2)}$ is a Pauli matrix with $\pm 1$ along the diagonal and $0$ on the off-diagonal.  The effective Hamiltonian for gapped TSDM is expressed as below,

\begin{eqnarray}
\hat{H}_{\xi}({\bf k}|a,\tau,\Delta)=\xi\tau\hbar\upsilon_{F}k_{y}\hat{\Sigma}_{0}^{(2)}+\hbar a k_{x}^{2}\hat{\Sigma}^{(2)}_{x}+\hbar\upsilon_{F}k_{y}\hat{\Sigma}_{y}^{(2)}+\Delta\hat{\Sigma}^{(2)}_{z}
\end{eqnarray}
where $\xi$ is a valley parameter, $0\leq \tau<1$ denotes the degree of  tilting as a parameter, and $\upsilon_{F}$ is the Fermi velocity. Notice that tilting is applied only in the $k_{y}$ direction as shown in the first term. There are linear-like $\hbar\upsilon_{F}k_{y}$ expressions in the first and third terms of the Hamiltonian which show the existence of linear dispersion in the $k_{y}$ direction. The parameter $a$ in the second term stands for $\hbar/2m^{\ast}$ where $m^\ast$ is the effective mass, such that $\hbar a k_{x}^{2}\equiv \frac{\hbar^{2}k_{x}^{2}}{2m^{\ast}}$ shows the existence of quadratic energy dispersion in $k_{x}$ direction. In the last term, $\Delta$ represents the magnitude of spin-orbit coupling (SOC).  Note that $\hat{\Sigma}^{(2)}_{x,y,z} $ are Pauli matrices.  From the Hamiltonian of this gapped TSDM, we obtain the following energy eigenvalues


\begin{eqnarray}
\label{eigen}
\varepsilon (k_{x},k_{y}) = A k_{y} + \lambda\sqrt{B
k_{y}^{2} + C k_{x}^{4} + \Delta^{2}}
\end{eqnarray}
and we also obtain the corresponding wave function which is

\begin{eqnarray}
\label{eigenfunction}
\ket{{\bf k}|a,\tau,\Delta} =\frac{1}{\sqrt{2+\frac{\Delta^{2}}{Bk_{y}^{2}+Ck_{x}^{4}}}}
\left(
\begin{array}{cc}
1\\
\lambda\frac{\sqrt{Bk_{y}^{2}+Ck_{x}^{4}+\Delta^{2}}}{\sqrt{C}k_{x}^{2}-i\sqrt{B}k_{y}}
\end{array}\right)\
\end{eqnarray}
where $A \equiv \hbar \xi \tau v_{F}$, $B \equiv \hbar^{2} v_{F}^{2}$, and $C \equiv \hbar^{2}a^{2}$. The extremum of $\varepsilon (k_{x},k_{y})$ in Eq.~(\ref{eigen}) is obtained by setting the first derivative with respect to $k_{x}$ or $k_{y}$ equal to zero. The extremum is at $k_{x} = 0$ and $k_{y} = k_{0}^{(c,\upsilon)}$, where $k_{0}^{(c,\upsilon)}$ is defined as 

\begin{eqnarray}
\label{k0}
k_{0}^{(c,\upsilon)} = - \frac{\lambda A \Delta}{\sqrt{B^{2} - A^{2}B}}\  .
\end{eqnarray}
In this notation, $k_{0}^{(c)}$ denotes  the  momentum vector for the minimum of the conduction band when $\lambda=1$, and $k_{0}^{(\upsilon)}$ is the  wave vector for  the maximum of the  valence band when $\lambda=-1$.  In a straightforward way, we calculate the effective mass of electron at the minimum of the conduction band in both $k_{x}$ and $k_{y}$ directions:

\begin{eqnarray}
\label{meffective}
\frac{\partial^{2} \varepsilon(0,k_{0}^{(c)})}{\partial k_{x}^{2}} \rightarrow 0, \ \ \ \ m_{y}^{c}=\frac{\hbar^{2}}{\frac{\partial^{2} \varepsilon(0,k_{0}^{(c)})}{\partial k_{y}^{2}}}=\frac{\Delta}{\upsilon_{F}^{2}}\left(\frac{1}{1-\tau^{2}}\right)^{3/2}
\end{eqnarray}
We observe that there exists a heavy effective mass in the $x$ direction. This  crucial property is due to the fact  that the second derivative of $\varepsilon(k_x,k_{0})$ with respect to $k_{x}$ tends to zero at the extremum $k_x=0$. In contrast, provided that the tilting parameter is less than $1$, there is finite value for the effective mass in the $y$ direction. Therefore, we consider motion along the  $y$ direction only. This anisotropic behavior is also evident in the energy dispersion.

\begin{figure}[h]
\centering
\begin{subfigure}{.4\textwidth}
\refstepcounter{subfigure}
\includegraphics[width=0.7\columnwidth]{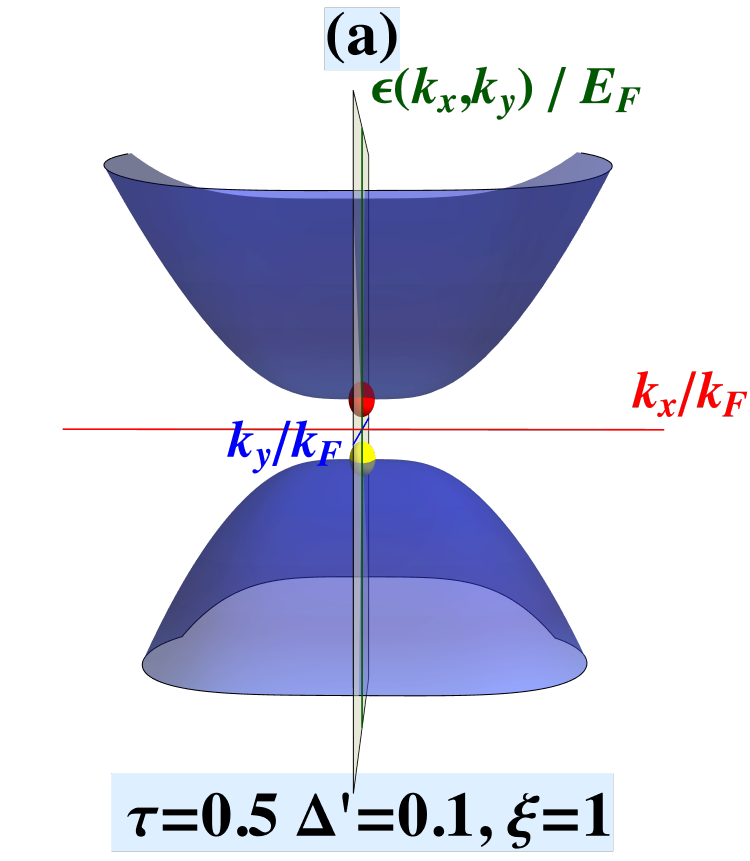}
\caption*{}
\label{fig1}
\end{subfigure}
\hspace{0.03\textwidth}
\begin{subfigure}{.4\textwidth}
\refstepcounter{subfigure}
\includegraphics[width=0.7\columnwidth]{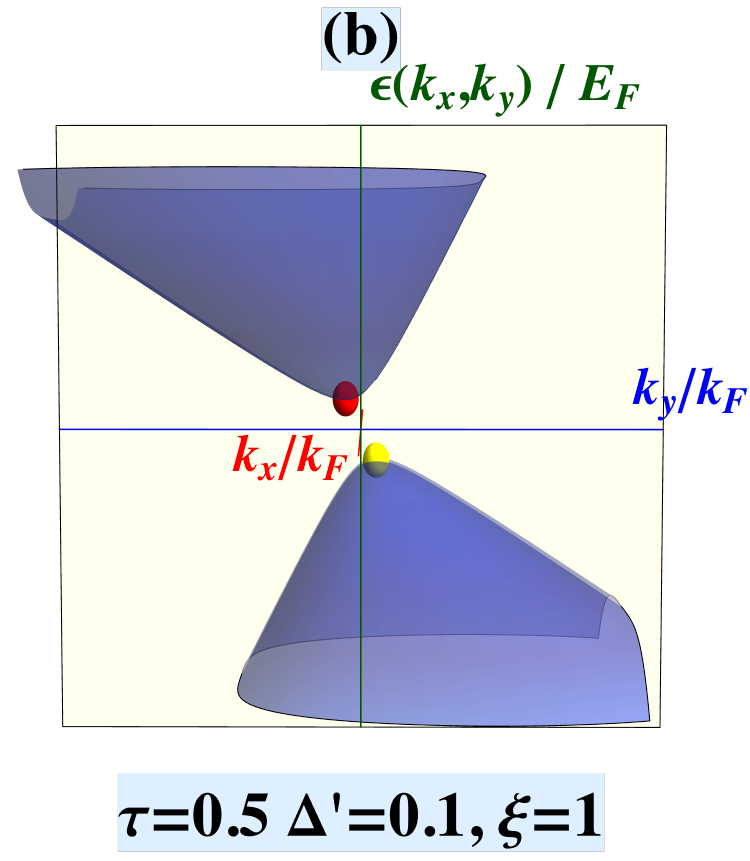}
\caption*{}
\label{fig2}
\end{subfigure}
\hspace{0.03\textwidth}
\begin{subfigure}{.5\textwidth}
\refstepcounter{subfigure}
\includegraphics[width=0.95\columnwidth]{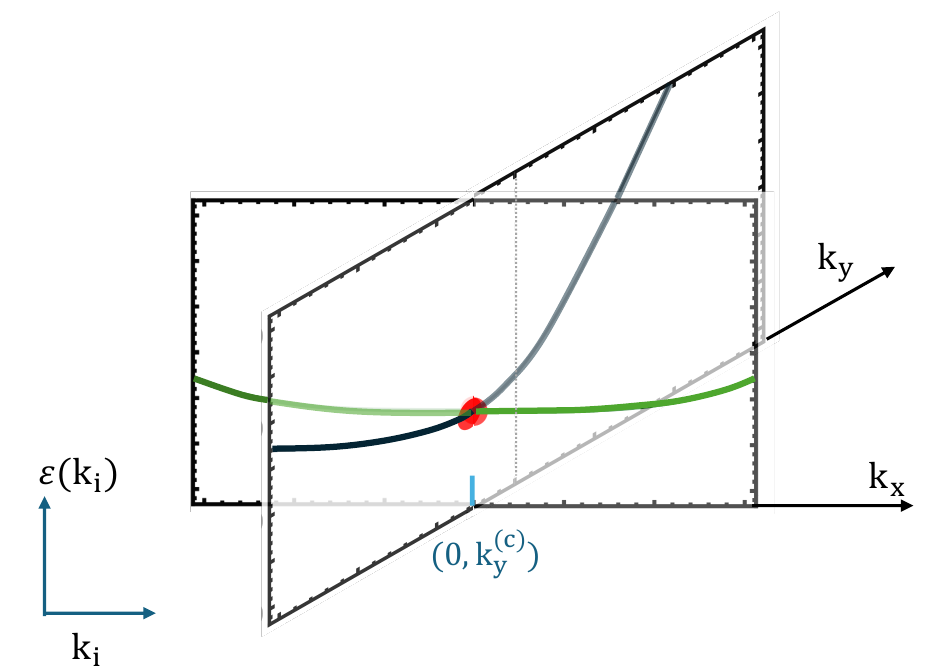}
\caption*{}
\label{fig3}
\end{subfigure}
\captionsetup{singlelinecheck=off,justification=raggedright}
\caption{(Color online) Three-dimensional view of the energy dispersion in unit of $E_{F}=\hbar\upsilon_{F} k_{F}$ for tilting $\tau=0.5$ and energy gap parameter $\Delta^{\prime}=0.1$ where $\Delta^{\prime}\equiv \Delta/E_{F}$.  The Fermi velocity is denoted by  $\upsilon_{F} $.The semi-transparent  $k_{y} -\varepsilon (k_{x},k_{y})$ reference plane intersects the energy dispersion at $k_{x}=0$. The same energy dispersions is viewed in two different directions where (a) is viewed from an direction that reveals the quadratic dispersion along the $k_{x}$ momentum axis and (b) is viewed from another direction that shows linear dispersion along the $k_y$ momentum axis. The red and yellow dots correspond to the minimum of conduction band and maximum of valence band respectively. (c)Schematic diagram of Two-dimensional energy dispersions near the minimum of the conduction bands which are plotted with respect to $k_{x}$ and $k_{y}$ when $k_{y}=k_{0}^{(c)}$ and $k_{x}=0$ correspondingly.}
\label{energy3d}
\end{figure}

In Fig.~\ref{energy3d}, we plot the energy dispersion of gapped TSDM in unit of $E_{F}=\hbar\upsilon_{F}k_{F}$ when tilting is $\tau=0.5$, and the energy gap parameter is $\Delta^\prime=0.1$. We observe that, in Fig.~\ref{fig1},  which shows the dispersion along the $k_{x}$ momentum axis, even though the overall structure is quadratic, if we focus near the extremum, the nearly flat energy band is exhibited in the presence of a gap, which shows the characteristic for heavy effective mass. In contrast, Fig.~\ref{fig2} shows the dispersion along the $k_{y}$ momentum axis, which is overall linear, but quadratic near the extrema,  thereby resulting in a finite  effective mass. In addition to the energy dispersion, we also indicated the positions of the extrema obtained from Eq.~(\ref{k0}) where the minimum of the conduction band is represented by a red sphere and the maximum of the valence band is denoted by a yellow sphere. In Fig.~\ref{fig1}, we observe that the minimum of the conduction band and the maximum of the valence band are vertically aligned at $k_{x}=0$, and directly placed on the reference plane of $\varepsilon (k_{x},k_{y})-k_{y}$, while in Fig.~\ref{fig2}, the minimum of the conduction band is placed at $k_{y}=k_{0}^{(c)}$ and the maximum of the valence band is placed at $k_{y}=k_{0}^{(\upsilon)}$ indicating the mismatching of extrema  in the $k_{y}$ direction. The shifts of the minimum and maximum from the origin along the $k_{y}$ axis are the same in magnitude but opposite in sign, creating the dark exciton that is symmetric about $k_{y}=0$. We also notice that the position of the extrema are dependent on the magnitude of the tilting parameter such that, as the tilting parameter $\tau$ is increased, the distance between the two extrema  is also increased, as we can see from Eq.~(\ref{k0}). This will result in an increase in the lifetime of the dark exciton as well. However, as we are interested in the region near the extrema, we will consider the magnitude of tilting parameter in the limit of small momentum. 
\medskip
\par

We now expand the square root in Eq.~(\ref{k0}) as a Taylor series to the order of $k_{x}^{4}$ and $\left(k_{y} - k_{0}\right)^{2}$. For this, we obtain from Eq.~(\ref{eigen}) the following result:

\begin{eqnarray}
\label{eigen22} \varepsilon (k_{x},k_{y}) = A k_{0} + \lambda
\sqrt{W}  + \frac{\lambda B \Delta^{2}}{2W^{3/2}} \left(k_{y} -
k_{0}\right)^{2} + \frac{\lambda C}{2\sqrt{W}} k_{x}^{4},
\end{eqnarray}
where

\begin{eqnarray}
\label{W} W =  B k_{0}^{2} + \Delta^{2} \ .
\end{eqnarray}
We can rewrite Eq.~(\ref{eigen22}) in the following form:

\begin{eqnarray}
\label{eigen33} \varepsilon (k_{x},k_{y}) =  \gamma +  \beta k_{y} +
\alpha k_{y}^{2} +   \frac{\lambda C}{2\sqrt{W}} k_{x}^{4}\  ,
\end{eqnarray}
where

\begin{eqnarray}
\label{gamma} 
\gamma = A k_{0} + \lambda \sqrt{W} + \frac{\lambda B
\Delta^{2}k_{0}^{2}}{2 W^{3/2}} ,
\end{eqnarray}

\begin{eqnarray}
\label{beta} \beta =  - \frac{\lambda B \Delta^{2} k_{0}}{W^{3/2}} ,
\end{eqnarray}

\begin{eqnarray}
\label{alpha} \alpha =  \frac{\lambda B \Delta^{2}}{2 W^{3/2}} .
\end{eqnarray}

\medskip
\par

Replacing $k_{x}$ and $k_{y}$ by $-i \partial/\partial x$ and $-i
\partial/\partial y$, correspondingly, one obtains from
Eq.~(\ref{eigen33}) the following expression for the Hamiltonian:

\begin{eqnarray}
\label{ham} 
\hat{H} =  \hat{H}_{x} +  \hat{H}_{y}\  ,
\end{eqnarray}
where

\begin{eqnarray}
\label{hamx} 
\hat{H}_{x} = - \frac{\lambda C}{2\sqrt{W}}
\frac{\partial^{4}}{\partial x^{4}}  ,
\end{eqnarray}
and
 
\begin{eqnarray}
\label{hamy} 
\hat{H}_{y} = - \alpha \frac{\partial^{2}}{\partial
y^{2}} - i \beta \frac{\partial}{\partial y} + \gamma \ .
\end{eqnarray}

\medskip
\par
We now represent the eigenfunction of the Hamiltonian $\hat{H}$ in Eq.~(\ref{ham}) as $\Psi(x,y) = \psi_{x}(x) \psi_{y}(y)$. We represent the eigenvalue of  the Hamiltonian $\hat{H}$ in Eq.~(\ref{ham}) as $E = E_{x} + E_{y}$. We represent the wave function $\psi_{y}(y)$ for $\hat{H}_{y}$ as

\begin{eqnarray}
\label{psi} 
\psi_{y} (y) = e^{\kappa y} \phi(y),
\end{eqnarray}
where

\begin{eqnarray}
\label{kappa} 
\kappa = -  \frac{i \beta}{2 \alpha} .
\end{eqnarray}
Substituting Eq.~(\ref{kappa}) into Eq.~(\ref{psi}), one obtains

\begin{eqnarray}
\label{phi} 
\psi_{y} (y) = e^{-i \frac{\beta}{2 \alpha} y} \phi(y) ,
\end{eqnarray}
Also, substituting Eq.~(\ref{phi}) into Eq.~(\ref{hamy}) and solving the
eigenvalue and eigenfunction problem $\hat{H}_{y} \psi_{y} (y) =
E_{y} \psi_{y} (y)$ one obtains

\begin{eqnarray}
\label{eigenphi} - \alpha \frac{\partial^{2}}{\partial y^{2}} \phi
(y) + \left(\gamma - \frac{\beta^{2}}{4 \alpha}\right)\phi_{y} (y) =
E_{y}\phi_{y}(y) .
\end{eqnarray}

\medskip
\par

For the Hamiltonian $\hat{H}_{y}$ given by Eq.~(\ref{hamy}), the eigenfunction $\psi_{y}(y)$ is given by

\begin{eqnarray}
\label{psiy} 
\psi_{y} (y) = \mathcal{K}_{y}  e^{i\left(k_{y} -
\frac{\beta}{2 \alpha}\right) y} \  ,
\end{eqnarray}
where the constant  $\mathcal{K}_{y}$  is given by the normalization condition.

\medskip
\par

The eigenvalue of the Hamiltonian  $\hat{H}_{y}$ given by Eq.~(\ref{hamy}) is given by
 
\begin{eqnarray}
\label{Ey} 
E_{y} = \alpha k_{y}^{2} -  \frac{\beta^{2}}{4 \alpha}  +
\gamma ,
\end{eqnarray}
where $k_{y}$ is counted relative to the extremum wave vector $k_{0}$.

\medskip
\par

For the Hamiltonian $\hat{H}_{x}$ given by Eq.~(\ref{hamx}) the eigenfunction $\psi_{x}(x)$ is given by

\begin{eqnarray}
\label{psix} \psi_{x} (x) = \mathcal{K}_{x}  e^{ik_{x}x}  ,
\end{eqnarray}
where the constant  $\mathcal{K}_{x}$  is given by the normalization condition. The eigenvalue of the Hamiltonian  $\hat{H}_{x}$ given by
Eq.~(\ref{hamx}) is given by

\begin{eqnarray}
\label{Ex} 
E_{x} = \frac{\lambda C}{2 \sqrt{W}} k_{x}^{4} .
\end{eqnarray}

\section{A single dipolar exciton in a double layer of TSDM}

\begin{figure}[h]
\centering
\includegraphics[width=0.45\columnwidth]{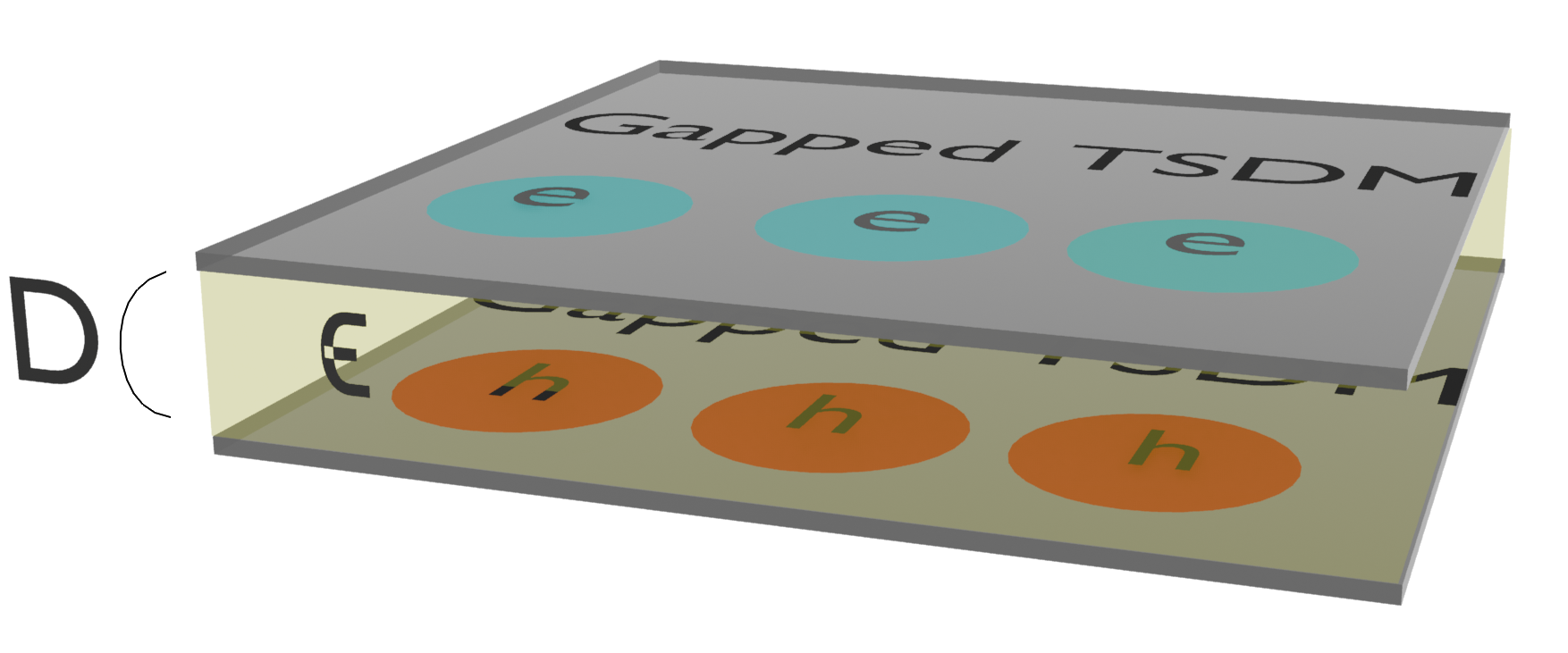}
\captionsetup{singlelinecheck=off,justification=raggedright}
\caption{(Color online) Two layers of gapped TSDM which is separated by a spacer with dielectric constant $\epsilon$ with separation D. The electrons and holes are separated into the top and bottom layers respectively.}
\label{twolayers}
\end{figure}

The velocity of an electron $\mathbf{v} = (v_{x},v_{y})$ is given by the following expression
 
 \begin{eqnarray}
\label{v} v_{x} = \frac{1}{\hbar}\frac{\partial E}{\partial k_{x}}
\sim k_{x}^{3} , \ \ \ \  v_{y} = \frac{1}{\hbar}\frac{\partial
E}{\partial k_{y}} \sim k_{y}.
\end{eqnarray}
Considering a weakly interacting dilute system of dipolar excitons, formed by spatially separated electrons and holes in a double layer of tilted semi-Dirac materials (TSDMs), we are interested in small momenta. According to Eq.~(\ref{v}), at small momenta, $v_{x} \ll v_{y}$. Moreover, Eq.~(\ref{meffective}) shows that  since there is heavy effective mass in the $x$ direction, it restricts motion of electrons in that direction. The nearly flat energy band near the extremums in $k_{x}$ direction is also observed in Fig.~\ref{fig2} in the presence of a gap. Therefore, one can consider the motion of dipolar excitons in the $y$ directions only.  Therefore, we will consider the one-dimensional (1D) superfluidity of dipolar excitons only in the $y$ direction neglecting the motion of dipolar excitons  in $x$ direction.
\medskip
\par 

We consider two monolayers of TSDM, separated by an insulator with dielectric constant $\epsilon$. The distance between these two monolayers is labeled $D$ as shown in Fig.~\ref{twolayers}. We assume that there are electrons in one monolayer of TSDM. and holes in another monolayer of TSDM. We take into account the motion of dipolar excitons in the $y$ direction only.  In this section, we deal with the Schr\"{o}dinger equation for one electron in one monolayer and one hole in another layer:

\begin{eqnarray}
\label{hamyex} \left[- \alpha \frac{\partial^{2}}{\partial
y_{1}^{2}} - i \beta \frac{\partial}{\partial y_{1}} + \gamma
  - \alpha \frac{\partial^{2}}{\partial
y_{2}^{2}} - i \beta \frac{\partial}{\partial y_{2}} + \gamma
 + V(\left| x_{1} - x_{2} \right|, \left|y_{1} - y_{2}\right|) \right] \Psi (y_{1},y_{2}) = E \Psi (y_{1},y_{2}) ,
\end{eqnarray}
where $\mathbf{r}_{1} = (x_{1}, y_{1})$,  and $\mathbf{r}_{2} =
(x_{2},y_{2})$ are the 2D coordinate vectors in the plane of TSDM
monolayers for an electron ($1$) and a hole ($2$), correspondingly,
$E$ and $\Psi (y_{1},y_{2})$ are the energy and the wave function of
an electron-hole pair, correspondingly, and $V(\left| x_{1} - x_{2}
\right|, \left|y_{1} - y_{2}\right|)$ is the potential energy of the
attraction between an electron and a hole, given by

\begin{eqnarray}
\label{attract}
 V(\left| x_{1} - x_{2} \right|, \left|y_{1} - y_{2}\right|)
 = - \frac{k e^{2}}{\epsilon \sqrt{\left( x_{1} - x_{2} \right)^{2} + \left( y_{1} - y_{2} \right)^{2} + D^{2}}}  \  ,
\end{eqnarray}
where $k = 9 \times 10^{9} \ N \times m^{2}/C^{2}$, and  $e$ is the charge of an electron. In Eq.~(\ref{hamyex}) for the coefficients $\alpha$, $\beta$, and $\gamma$ we are using $\lambda = 1$. We introduce the effective electron and hole masses $m_{e}$ and
$m_{h}$, which is derived from Eq.~(\ref{meffective}), correspondingly:

\begin{eqnarray}
\label{mass} 
m_{e} = m_{h} = m_{y}^{c} = \frac{\hbar^{2}}{2 \alpha} .
\end{eqnarray}
\medskip
\par  
We introduce the constants $\tilde{p}_{e}^{(0)}$ and $\tilde{p}_{h}^{(0)}$, correspondingly:

\begin{eqnarray}
\label{mass1} \frac{\hbar^{2}\tilde{p}_{e}^{(0)}}{m_{e}}  =
\frac{\hbar^{2}\tilde{p}_{h}^{(0)}}{m_{h}} = \beta .
\end{eqnarray}
Then Eq.~(\ref{hamyex}) can be written in the form:

\begin{eqnarray}
\label{hamyex1} \left[- \frac{\hbar^{2}}{2 m_{e}}
\frac{\partial^{2}}{\partial y_{1}^{2}} - i
\frac{\hbar^{2}\tilde{p}_{e}^{(0)}}{m_{e}} \frac{\partial}{\partial
y_{1}} + \gamma
  - \frac{\hbar^{2}}{2 m_{h}} \frac{\partial^{2}}{\partial
y_{2}^{2}} - i \frac{\hbar^{2}\tilde{p}_{h}^{(0)}}{m_{h}}
\frac{\partial}{\partial y_{2}} + \gamma
 + V(\left| x_{1} - x_{2} \right|, \left|y_{1} - y_{2}\right|) \right] \Psi (y_{1},y_{2}) = E \Psi (y_{1},y_{2}) ,
\end{eqnarray}
\medskip
\par 
We introduce variables for the  center-of-mass of an electron-hole pair $\mathbf{R} =(X,Y)$ and the relative motion of an electron and a hole $\mathbf{r} = (x,y)$, $X =  (m_{e} x_{1} + m_{h} x_{2})/(
m_{e}+ m_{h})$, \
 $Y = (m_{e} y_{1} + m_{h} y_{2})/(
m_{e}+ m_{h})$,  \   $x = x_{1} - x_{2} \ ,
 y = y_{1} - y_{2}$~,~and~$r^{2}=x^2+y^2$. 
We write  $\Psi(y_{1},y_{2})$ in the form $\Psi(y_{1},y_{2}) =
\Psi(Y,y) = \varphi(Y) \hspace{0.1cm} \varphi(y)$, where
$\varphi(Y)$ is the wave function for the center-of-mass and
$\varphi(y)$ is the wave function for the relative motion of an
electron and a hole. The wave function for the center of mass is
given by the 1D Schr\"{o}dinger  equation:

\begin{eqnarray}
\label{hamyexCOM} \left[- \frac{\hbar^{2}}{2 M}
\frac{\partial^{2}}{\partial Y^{2}} - {i}
\frac{\hbar^2}{M}(\tilde{p}_e^{(0)} + \tilde{p}_h^{(0)})
 \frac{\partial}{\partial Y} + 2
\gamma \right] \varphi(Y)
  = E_{COM} \varphi(Y) \ , 
\end{eqnarray}
where $M = m_{e} + m_{h}$. The wave function for the center of mass is given by the 1D
Schr\"{o}dinger  equation:

\begin{eqnarray}
\left[ - \frac{\hbar^2}{2\mu}\frac{\partial^2}{\partial y^2_{}}  -
i\frac{\hbar^2}{\tilde{\mu}^*}\frac{\partial}{\partial y_{}} +
V\left(\sqrt{y^2 + x^2 + D^2}\right)\right] \varphi (y) =
\varepsilon_{rel}  \varphi(y)   \ , 
\label{schrod2Dreal}
\end{eqnarray}
where the constants $\mu$  and $\tilde{\mu}^*$ are defined by

\begin{eqnarray}
\mu = \frac{m_{e} m_{h}}{m_{e} + m_{h}}, \hspace{0.6cm}
\tilde{\mu}^{*} = \frac{m_{e} m_{h}}{m_{e} \tilde{p}^{(0)}_h + m_{h}
\tilde{p}^{(0)}_e} \ . \label{effectiveMassesXY}
\end{eqnarray}

\medskip
\par 
Assuming $y^{2} \ll D^{2} + x^{2}$, one can expand the potential, given by Eq.~(\ref{attract}) in a Taylor series in terms of $y^{2}/\left(D^{2} + x^{2}\right)$. By limiting ourselves to the first order with respect to $y^{2}/\left(D^{2} + x^{2}\right)$, we obtain

\begin{eqnarray}
V(r) = -V_0 + \eta r^2 \ ,
 \label{expand}
\end{eqnarray}
where
 
\begin{eqnarray}
V_{0}=\frac{ke^{2}}{\epsilon \tilde{D}(x)},\hspace{1cm} \eta
=\frac{ke^{2}}{2\epsilon \tilde{D}^{3}(x)} , \label{V0g}
\end{eqnarray}
where $\tilde{D}(x) = \sqrt{D^{2} + x^{2}}$.

\medskip
\par 

We assume that $\varphi(y)$ has the form of two functions multiplied as seen below

\begin{eqnarray}
\varphi(y) = f(y) \cdot g(y) \ , 
\label{schy1Dcomp}
\end{eqnarray}
where

\begin{eqnarray}
\label{gy} 
g(y) = e^{{i}\frac{\tilde{a}_1 y}{2a_2}} \ ,
\end{eqnarray}
where

\begin{eqnarray}
\label{a1}
 a_2 = -\frac{\hbar^2}{2 \mu}, \hspace{0.2cm} \tilde{a}_1 =
\hspace{0.04cm} \frac{\hbar^2}{\tilde{\mu}^*} \ .
\end{eqnarray}
Substituting Eqs.~(\ref{schy1Dcomp}),~(\ref{gy}), and~(\ref{expand}) into Eq.~(\ref{schrod2Dreal}), one obtains

\begin{eqnarray}
a_2 \frac{\partial^2}{\partial{y}^2}f(y) + \eta y^2 f(y) =
\left(\varepsilon_{rel} + V_{0}  + \frac{\hbar^{2}\mu}{2
\tilde{\mu}^{*2}} - 2 \gamma  \right) f(y) \ . \label{fy}
\end{eqnarray}

\medskip
\par 
The normalized eigenfunctions for Eq.~(\ref{schrod2Dreal}) with the expansion~(\ref{expand}) are given by~\cite{landaubook}

\begin{eqnarray}
\psi_m (y) = e^{-{i}\frac{\mu y}{\tilde{\mu}^{*}}}
\frac{1}{\pi^{1/4} a_y^{1/2}} \frac{1}{\sqrt{2^m m!}}
e^{-y^2/(2a_y^2)} H_m \left(\frac{y}{a_y}\right) \ ,
\label{schy1Dsol}
\end{eqnarray}
where $m = 0, 1, 2, 3, \cdots$  are  quantum numbers, $ H_m (\frac{y}{a_y}) $ are Hermite polynomials and $ a_y = (\hbar/(\sqrt{2 \mu \eta})^{1/2}$. The corresponding eigenenergies are 

\begin{eqnarray}
\varepsilon_{rel} = \varepsilon_{m}^{(y)} = -V_0 + \hbar
\sqrt{\frac{2 \eta (x)}{\mu}}(m + 1/2) - \frac{\hbar^2
\mu}{2\tilde{\mu}^{*2}} + 2 \gamma . \label{schx1Deigenenergy}
\end{eqnarray}

\medskip
\par 
The binding energy $E_{b}$ of a dipolar exciton can be written as

\begin{eqnarray}
E_{b} =  - \varepsilon_{m=0}^{(y)} = V_0 -  \frac{\hbar}{2}
\sqrt{\frac{2 \eta(x)}{\mu}} + \frac{\hbar^2 \mu}{2\tilde{\mu}^{*2}}
- 2 \gamma \ .
\label{Eb}
\end{eqnarray}
Note that Eq.~(\ref{Eb}) provides the exciton binding energy for the both intravalley excitons with $\xi = 1$ and $\xi = - 1$, formed by an electron and a hole in the same valley. For the intervalley excitons, formed by an electron and a hole in different valleys,  $2 \gamma$ in Eqs.~(\ref{schx1Deigenenergy}) and~(\ref{Eb}) has to be replaced by $2\tilde{\gamma}$ given by

\begin{eqnarray}
\label{gammatild} 
2 \tilde{\gamma} = 2 \sqrt{W} + \frac{B
\Delta^{2}k_{0}^{2}}{W^{3/2}} ,
\end{eqnarray}
As it follows from Eq.~(\ref{Eb}), the exciton binding energy $E_{b}$ depends on the coordinate $x$ as a parameter and the interlayer separation $D$. Substituting in all the corresponding parameters to Eq.~(\ref{Eb}), we obtain (Here, for all the coefficients, $\lambda=1$)

\begin{eqnarray}
E_{b}=\frac{ke^{2}}{\epsilon\sqrt{D^{2}+x^{2}}}-\frac{\hbar}{2}\sqrt{\frac{ke^{2}}{\epsilon(D^{2}+x^{2})^{3/2}}\cdot\frac{2\upsilon_{F}^{2}(1-\tau^{2})^{3/2}}{\Delta}}-2\lambda\Delta\sqrt{1-\tau^{2}}
\label{eq2}
\end{eqnarray}

\begin{figure}[h]
\centering
\begin{subfigure}{.4\textwidth}
\refstepcounter{subfigure}
\centering
\includegraphics[width=.89\columnwidth]{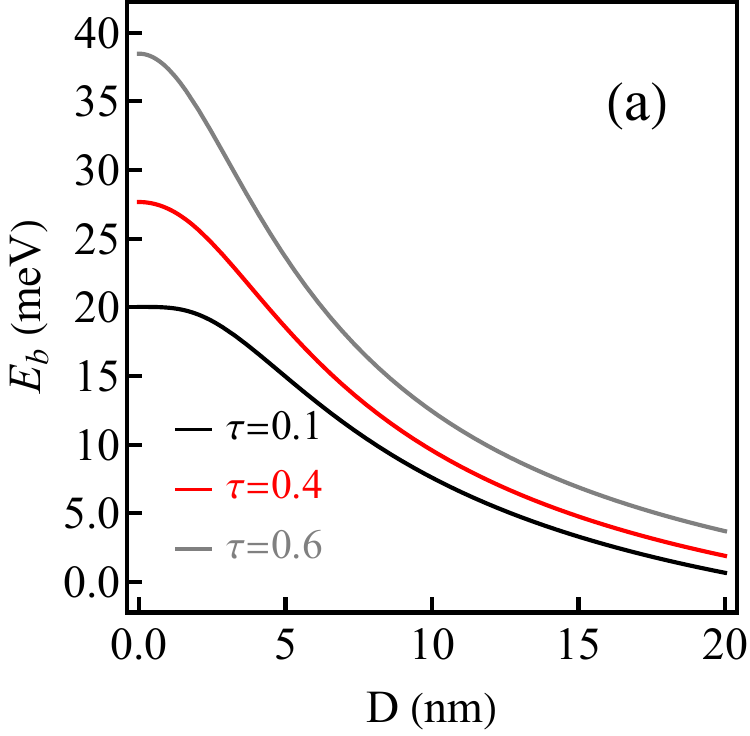}
\caption*{}
\label{sf3}
\end{subfigure}%
\begin{subfigure}{.4\textwidth}
\refstepcounter{subfigure}
\centering
\includegraphics[width=.89\columnwidth]{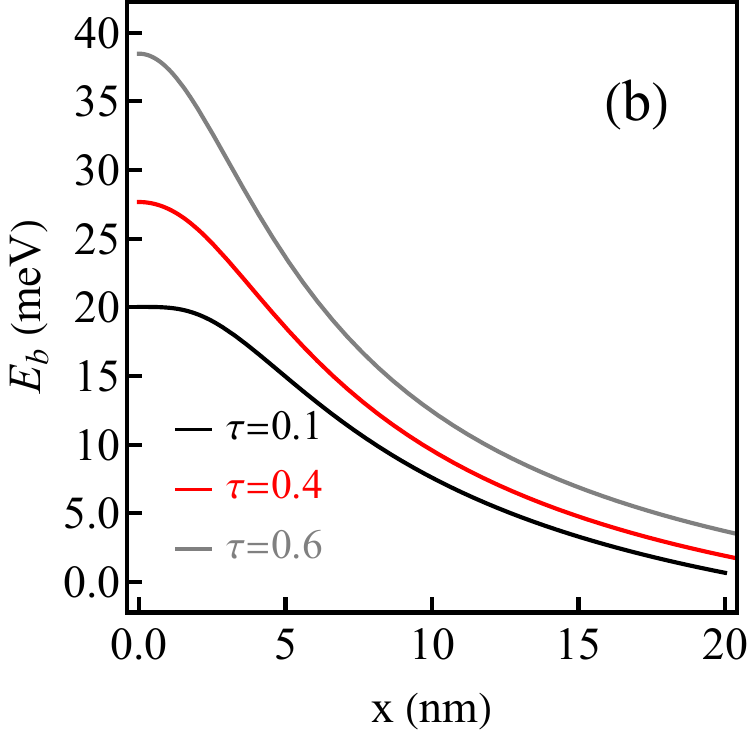}
\caption*{}
\label{sf4}
\end{subfigure} \captionsetup{singlelinecheck=off,justification=raggedright}
\caption{(Color online) (a) Plots of the exciton binding energy $E_{b}$  versus the distance $D$ between two parallel layers  for chosen x  at $3.3$ nm.  The variable x is the separation between the electron and hole measured parallel to the planes. (b) Plots of exciton binding energy $E_{b}$ with respect to x when D is fixed at $3.3$ nm. In both sets of plots, the Fermi velocity $\upsilon_{F}=10^{5}$ m/s, the background dielectric constant $\epsilon=4.9$, and the energy gap $\Delta$ is set to $5.0$ meV. The three curves correspond to three different magnitudes of tilting.}\  .
\label{figure2}
\end{figure}

It is clear from Eq. (\ref{eq2})  that the dependence of the binding energy on $x$ and $D$ is the same as shown in Figs. \ref{sf3} and \ref{sf4}. For both plots, when the interlayer separation $D$ or the in-plane electron-hole separation along the coordinate $x$  is increased, the binding energy is decreased. When tilting is increased, the binding energy is increased for both plots. When we plot the binding energy with respect to the separation D between two layers, we fixed x=$3.3$ nm, which is equal to the thickness of $10$ layers of h-BN. \cite{Martins} We used dielectric constant $\epsilon=4.9$ which is approximately the dielectric constant of h-BN. \cite{fogler} The magnitude of the gap is fixed at $\Delta=5$ meV and the Fermi velocity is $10^{5}$ m/s. It was experimentally observed that semi-Dirac-like behavior is observed in Landau level transitions of ZrSiS using magneto-infrared spectroscopy, and the Fermi velocity in the linear direction was around $1.3 \times 10^5$m/s \cite{Shao}. 
\medskip
\par

It is worthy of note  that the  Schr\"{o}dinger equation for the center-of-mass can be written as

\begin{eqnarray}
\left[- \frac{\hbar^2}{2 M}\frac{\partial^2}{\partial Y^2_{}} - {i}
\hspace{0.02cm} \frac{\hbar^2}{M}(\tilde{p}_e^{(0)} +
\tilde{p}_h^{(0)})  \ \  \frac{\partial}{\partial Y_{}} \right] \phi
(Y) = \varepsilon_{Y} \hspace{0.1cm} \phi(Y) \ ,
\label{schrodcom2DY}
\end{eqnarray}
 where $M = m_e + m_h$. For convenience we will use  notation $\tau' = \tilde{p}_e^{(0)}
+ \tilde{p}_h^{(0)}$.  The solution of Eq.~(\ref{schrodcom2DY}),
$\phi (Y)$ is given by

\begin{eqnarray}
\phi(Y) = \frac{1}{\sqrt{L_Y}} e^{i (\frac{P_Y}{\hbar} - \tau') Y} \
. \label{schrodcom2DXsol}
\end{eqnarray}

\medskip
\par 
The center-of-mass eigenenergy $\varepsilon_Y$ is given by
\begin{eqnarray}
E_{COM} = \varepsilon_Y = \frac{P_Y^2}{2M} - \frac{\hbar^2 \tau'^2}{2
M} \ .
 \label{schrodcom2DXEnergy}
\end{eqnarray}

\section{Energy Spectrum of Collective excitations}
\label{Hcolsec}

The  energy of a single non-interacting double layer of TSDM is given
by

\begin{equation}
\varepsilon_0( Q) = \varepsilon_0 + \frac{\hbar^2 Q^2}{2M}\  ,
\label{en_mass}
\end{equation}
 where $P_{Y} = \hbar Q$, $\varepsilon_0$  is the energy of the excitonic ground state and $M$ is the exciton's effective mass. The parameter $\varepsilon_0$  in Eq.~(\ref{en_mass}) denotes the energy required to create a dipolar exciton in the double layer of TSDM. Since  $\varepsilon_0$  is a constant energy shift, for convenience it can be assumed to be equal to zero.   We will analyze the spectrum of collective excitations for the dilute system of dipolar excitons in a double layer of TSDM by employing the approach analogous to one developed in Ref.~\cite{martins2025}.

\medskip
\par

Since excitons are composite bosons, consisting of electrons and holes, there are effects due to exchange interactions between the electrons and holes. However, at low densities and large interlayer separations $D$, the exchange interactions are negligible~\cite{dipolar2}. So, under these conditions, we can treat the system of dipolar excitons in the double layer of TSDM as a weekly interacting Bose gas, described by the effective Hamiltonian \cite{dipolar1,dipolar2,dipolar3,dipolar4,abrikosov}

\begin{equation}
\hat{H} = \sum_{Q} \varepsilon_0(Q)\hat{a}^\dagger_{Q}\hat{a}_{Q} +
\frac{g}{L_y}\sum_{Q_1,Q_2,Q_3}\hat{a}^\dagger_{Q_{1}}\hat{a}^\dagger_{Q_{2}}\hat{a}_{Q_{3}}\hat{a}_{Q_1+Q_2-Q_3},
\label{Ham_2q}
\end{equation}
where $\hat{a}^\dagger_{Q_i}$ and $\hat{a}_{Q_i}$ are the Bose operators of the creation and annihilation for excitons with momentum $Q$ and  $L_y$ is the length of the TSDM double layer in the $y$ direction, and $g$ is a coupling constant of the repulsion between the excitons.

\medskip
\par 
At low temperatures, almost all excitons belong to the Bose-Einstein condensate (BEC). We employ Bogoliubov's approximation for a weekly interacting Bose gas~\cite{abrikosov,fetter}. The chemical potential $\mu$ is obtained by minimizing $\hat{H}_{0}-\mu\hat{N}$ with respect to the one-dimensional concentration of dipolar excitons $n = N_y/L_y$, where $N_y$ is the number of dipolar excitons at the fixed coordinate $x$ and $\hat{H}_{0}$ is the Hamiltonian, given by Eq.~(\ref{Ham_2q}) for the excitons in the BEC at $Q = 0$, and the number operator $\hat{N}$ is defined as
 
 \begin{equation}
\hat{N} = \sum_{Q} \hat{a}^\dagger_{Q}\hat{a}_{Q}.
\end{equation}
Minimizing   $\hat{H}_{0}-\mu\hat{N}$ with respect to $n$
and replacing the operator $\hat{N}$ by $N = nL_y$, one obtains

\begin{equation}
\mu =  gn. \label{eqmu}\  .
\end{equation}
One can deduce the value for $g$ from a calculation similar to that in Refs.~\cite{dipolar1,dipolar2,dipolar3,dipolar4,abrikosov}. We assume that for the dilute exciton weakly interacting Bose gas, the distance $r$ between two dipolar excitons cannot be less than the distance from the dipolar exciton to the classical turning point $r_0$. This implies that the energy of two dipolar excitons cannot exceed twice the chemical potential:

\begin{equation}
U(r_0) \approx 2\mu, \label{tpoint}
\end{equation}
where $U(r_0)$ is the potential energy of two dipolar excitons  at a
distance $r_0$.

\medskip
\par
The potential energy  $U(r)$ of the repulsion  between two dipolar
excitons can be defined as

\begin{equation}
U(r) = 2V(r) - 2V\left(r\sqrt{1+\frac{D^2}{r^2}}\right),
\label{Ufull}
\end{equation}
where $V(r)$ is the potential energy of the interaction between two electrons or two holes in the same TSDM layer. For the dilute system under the assumption  $r\gg D$, one can consider the  interaction potential $V(r)$ to be the Coulomb potential $V = \frac{ke^2}{\epsilon r}$. Then one can expand Eq.~(\ref{Ufull}) and keep only the lowest order term in $D/r$. In this case, one obtains \cite{dipolar2}

\begin{equation}
U(r) = \frac{ke^2D^2}{\epsilon r^3}. \label{Ubom}
\end{equation}
One can obtain $g$  using  ~\cite{dipolar1,dipolar2,dipolar3}

\begin{equation}
g = \int_{r_0}^\infty U(r)dr,
\end{equation} which leads to

\begin{equation}
g = \frac{ke^2D^2}{2\epsilon r_0^2}.\label{eqg}
\end{equation}
Combining  Eqs. (\ref{eqmu}), (\ref{tpoint}), (\ref{Ubom}), and (\ref{eqg}), one obtains

\begin{eqnarray}
r_0 &=& \frac{1}{n}; \\
g &=& \frac{ke^2 D^2n^2}{2\epsilon} \  .
\end{eqnarray}
Thus, within the framework of the Bogoliubov approximation, instead of the Hamiltonian given by Eq.~(\ref{Ham_2q}), one uses the Hamiltonian for collective excitations $\hat{H}_{col}$, given by

\begin{equation}
\hat{H}_{col} = \sum_{Q\neq 0} \varepsilon(Q)
\hat{\alpha}_{Q}^\dagger\hat{\alpha}_{Q}, \label{Ham_col} \  ,
\end{equation}
where $\hat{\alpha}_{Q}^\dagger$ and $\hat{\alpha}_{Q}$ are the  creation and annihilation operators for the Bose quasiparticles with the energy dispersion written as

\begin{equation}
\varepsilon(Q) =
\left[\left(\varepsilon_0(Q)+\mu\right)^2-\mu^2\right]^{1/2}.
\label{disp_col}
\end{equation}
In the first order in $Q$, Eq. (\ref{disp_col}) can be rewritten as

\begin{equation}
\varepsilon(Q) = \hbar \sqrt{\frac{gn}{2M}}Q. \label{disp_col2}
\end{equation}
One can see that the energy dispersion in Eq.~(\ref{disp_col2}) is linear with respect to $Q$. Therefore, one can present Eq.~(\ref{disp_col2}) as $\varepsilon(Q) = \hbar c_s Q$, with the sound-velocity $c_s$, given by  $c_s = \sqrt{\frac{gn}{2M}}$. Substituting in all the parameters, it becomes,

\begin{eqnarray}
c_{s}=\sqrt{\frac{ke^{2}}{4\epsilon}\frac{D^{2}n^{3}\upsilon_{F}^{2}\cdot(1-\tau^{2})^{3/2}}{2\Delta}}.
\end{eqnarray}

\begin{figure}[h]
\centering
\begin{subfigure}{.4\textwidth}
\refstepcounter{subfigure}
\centering
\includegraphics[width=.89\columnwidth]{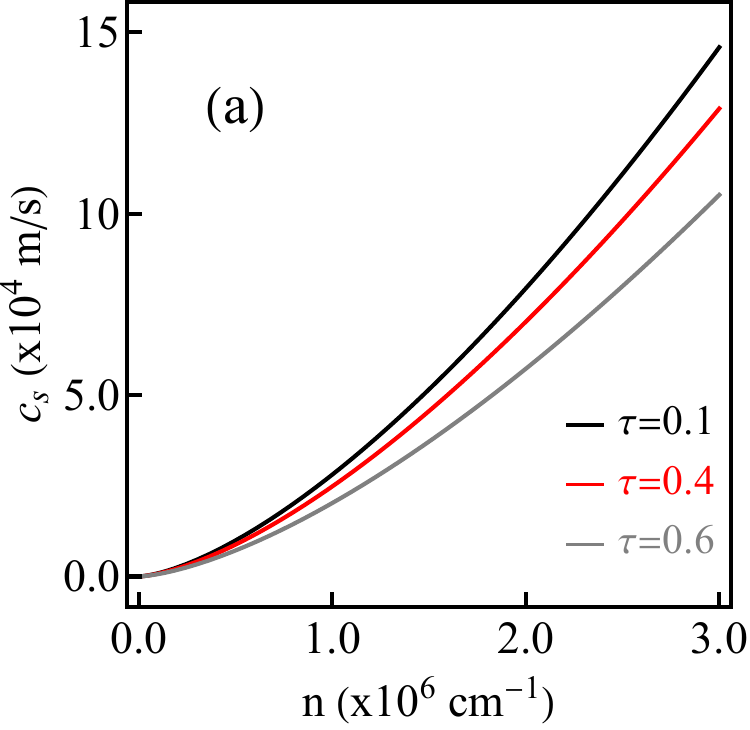}
\caption*{}
\label{cs3}
\end{subfigure}%
\begin{subfigure}{.4\textwidth}
\refstepcounter{subfigure}
\centering
\includegraphics[width=.89\columnwidth]{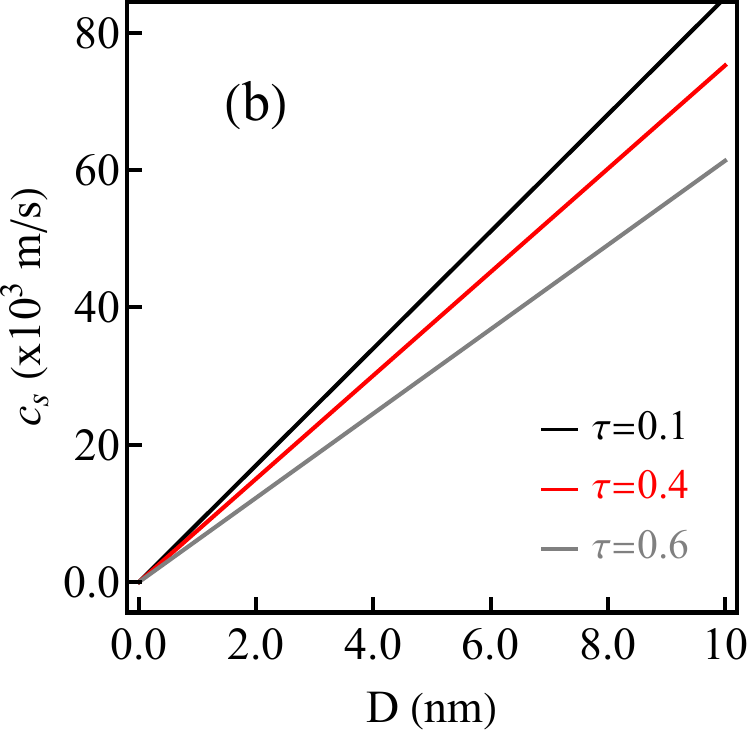}
\caption*{}
\label{cs4}
\end{subfigure} \captionsetup{singlelinecheck=off,justification=raggedright}
\caption{(Color online) (a) Plots of the sound velocity $c_{s}$ with respect to one-dimensional concentration n of dipolar excitons, when D  is fixed at $3.3$ nm. (b) Plots of the exciton binding energy $E_{b}$  versus  the distance D between the two layers, when n  is fixed at $1.0\times10^{6}$cm$^{-1}$. In both plots, the background dielectric constant is chosen as $\epsilon=4.9$ and the energy gap $\Delta$=$5.0$ meV. The three curves correspond to different tilting.}
\label{figure2}
\end{figure}

\medskip
\par 

\medskip
\par
Figure.~\ref{cs3} shows plots of the sound velocity as  functions of the one-dimensional concentration of dipolar excitons when D is fixed at $3.3$ nm. We observe that as the concentration is increased from zero to $3.0\times 10^{6}$cm$^{-1}$, the speed of sound is also increased. Additionally, as the tilting parameter is increased from $0.1$ to $0.6$, the curve is decreased. Figure~\ref{cs4} shows plots of the sound velocity with respect to the interlayer separation D, when the concentration n is fixed at $1.0\times10^{6}$cm$^{-1}$. As the separation is increased from zero to $10$ nm, the speed of sound is increased, and when the tilting parameter is increased from $0.1$ to $0.6$, the curve is decreased.

\section{Superfluidity of Dipolar Excitons in the Double Layer of TSDM}
\label{superfluid}

The spectrum of dipolar excitons in the weakly-interacting Bose gas of dipolar excitons in  the double layer of TSDM is sound-like as it can be seen in Eq.~(\ref{disp_col2}). Therefore, the dilute system of dipolar excitons in the TSDM double layer  satisfies the Landau criterion for superfluidity \cite{pitbook,landau},  and the critical velocity for superfluidity is equal to the sound velocity $c_{s}$. We will study the superfluidity in the dilute system of the dipolar excitons in the double layer of TSDM by following the approach analogous to one developed in Ref.~\cite{martins2025}. The density $\rho_{s}$ of the superfluid component at temperature $T$ is defined as $\rho_{s}(T) = \rho - \rho_n(T)$, where $\rho = Mn$ is the total density of dipolar excitons in the TSDM double layer,  and $\rho_n(T)$ is the density of the normal component. One can obtain the normal density $\rho_n(T)$ following the standard approach~\cite{abrikosov,dipolar1,dipolar2,dipolar3}.

\medskip
\par
Assuming that the exciton gas is moving along the $y$ direction through the sample with relative velocity $u$, one can consider that the superfluid component is moving with velocity $u$. At finite  temperatures, dissipating quasiparticles occur in the system. Since at low temperatures, the number of quasiparticles is small, one can study an ideal Bose gas of quasiparticles. We can obtain the mass current $J$ in the frame of reference of the superfluid component as
\medskip
\par

\begin{equation}
J = s\hbar^2 \int \frac{dQ}{2\pi\hbar} Qf[\varepsilon(Q)-\hbar Q u],
\label{J1}
\end{equation}
where $f(\varepsilon) = [\exp(\varepsilon/k_BT)-1]^{-1}$ is the Bose-Einstein distribution function for the quasiparticles, and $s = 16$ is the spin and valley degeneracy factor. Assuming the velocity $u$ to be small, expanding the integral in Eq. (\ref{J1}) with respect to $\hbar Qu/k_BT$ and keeping only the first order term, one obtains

\begin{equation}
J = -\hbar^3 s u \int   \frac{dQ}{2\pi\hbar} \  Q^2\frac{\partial
f[\varepsilon(Q)]}{\partial \varepsilon(Q)}. \label{J2}
\end{equation}
The density of the normal component $\rho_n$ is defined as
\cite{pitbook}

\begin{equation}
J = \rho_n u. \label{J3}\  . 
\end{equation}
In combining Eqs.~(\ref{J2}) and~(\ref{J3}), the density of the normal phase can be derived as

\begin{equation}
\rho_n = -\hbar^3 s \int \frac{dQ}{2\pi\hbar} Q^2\frac{\partial
f[\varepsilon(Q)]}{\partial \varepsilon(Q)}\ . 
\label{Eqrhon}
\end{equation}
Equation ~(\ref{Eqrhon}) can be reduced to the following expression

\begin{equation}
\rho_n(T) = \frac{I s(k_BT)^2}{\pi\hbar c_s^3}\  ,
\end{equation}
where $I = \int_0^\infty \frac{x^2e^x}{(e^x-1)^2} dx\approx 3.29$. Therefore, one can obtain the expression for concentration $n_s = \rho_s/M$ of the superfluid component as

\begin{equation}
n_s = n - \frac{I s (k_BT)^2}{\pi\hbar M c_s^3}.
\end{equation}

\medskip
\par 

If one defines the mean-field critical temperature $T_c$ for superfluidity   as the temperature at which all of the excitons belong to the normal component $\rho_n(T_c) = \rho = Mn$, the following expression for $T_c$ can be written as

\begin{equation}
T_c = \sqrt{\frac{\pi\hbar c_s^3 Mn}{I s k_B^2}}\ .
\end{equation}
Substituting all the parameters, it becomes

\begin{eqnarray}
T_{c}=\sqrt{\frac{\pi\hbar\left(\frac{ke^{2}D^{2}n^{2}}{4\epsilon}\right)^{3/2}\cdot\left(\frac{\upsilon_{F}^{2}(1-\tau^{2})^{3/2}}{2\Delta}\right)^{1/2}\cdot n^{5/2}}{Isk_{B}^{2}}}
\end{eqnarray}

\begin{figure}[h]
\centering
\begin{subfigure}{.4\textwidth}
\refstepcounter{subfigure}
\centering
\includegraphics[width=.89\columnwidth]{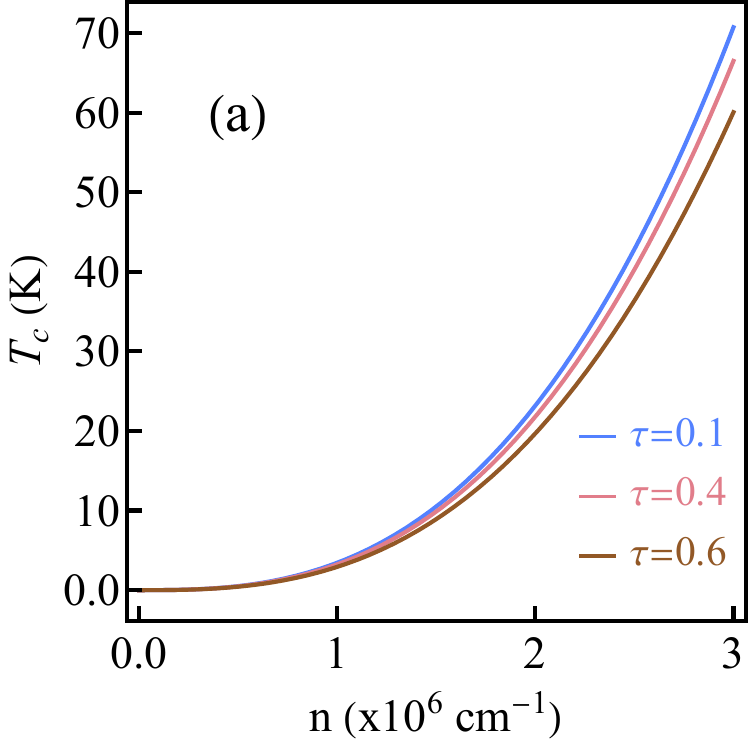}
\caption*{}
\label{tc3}
\end{subfigure}%
\begin{subfigure}{.4\textwidth}
\refstepcounter{subfigure}
\centering
\includegraphics[width=.89\columnwidth]{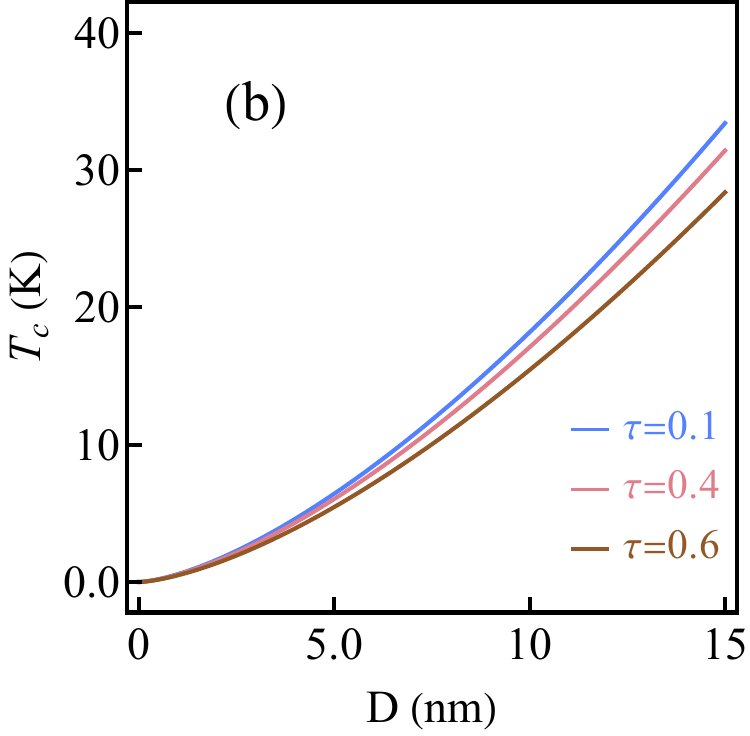}
\caption*{}
\label{tc4}
\end{subfigure} \captionsetup{singlelinecheck=off,justification=raggedright}
\caption{(Color online) (a)  The mean-field critical temperature $T_{c}$ as a function of  the one-dimensional concentration n of dipolar excitons when D  is chosen as $3.3$ nm.  (b) Plots of the mean-field critical temperature $T_{c}$ with respect to the distance D between the two layers  when n is fixed at $1.0\times10^{6}$ cm$^{-1}$. The background dielectric constant is set to $\epsilon=4.9$, and the energy gap $\Delta$ =$5.0$ meV. The Fermi velocity $\upsilon_{F}$ is chosen as  $10^{5}$ m/s. The three curves correspond to three different values for tilting.}\  .
\label{figure4}
\end{figure}

We plot the mean-field critical temperature $T_{c}$ with respect to n, the one-dimensional concentration of dipolar excitons when D is fixed at $3.3$ nm as shown in Fig.~\ref{tc3}. We note that as the concentration is increased, the temperature is also increased. We also plot the mean-field critical temperature $T_{c}$ with respect to the separation D, when n is fixed at $1.0\times10^{6}$ cm$^{-1}$, and observed that as the separation is increased from zero to $15.0$ nm, the temperature is also increased.

\section{Discussion and Conclusions}
\label{Discussion}

In this paper, we have investigated the binding energy and superfluidity of dark dipolar excitons in a double layer of tilted semi-Dirac materials (TSDMs). We have considered a system consisting of two TSDM monolayers separated by an insulating spacer, with electrons and holes residing in different layers. Our analysis demonstrates that the strongly anisotropic energy dispersion of TSDMs has important consequences for the properties of dipolar excitons and their collective behavior.

\medskip
\par 
The anisotropic energy dispersion of gapped TSDMs results in substantially different effective masses along the two in-plane directions.   Specifically, the effective mass along the $x$ direction becomes extremely large near the band extremum, whereas the effective mass along the $y$ direction remains finite. Consequently, the motion of excitons is strongly suppressed along the $x$ direction, allowing us to consider an effectively one-dimensional system with exciton transport along the $y$ direction. This anisotropy provides the physical basis for our investigation of one-dimensional superfluidity in the double-layer TSDM structure.

\medskip
\par

An important feature of the considered system is the momentum-space separation between the minimum of the conduction band and the maximum of the valence band. This separation results in the  formation of dark excitons, for which direct radiative recombination is suppressed by momentum conservation. Additionally, the spatial separation of electrons and holes in different layers gives rise to dipolar excitons with an electric dipole moment perpendicular to the layers. The combination of momentum-space and real-space separation can suppress exciton recombination and provide favorable conditions for studying long-lived exciton states and their collective properties.

\medskip
\par

We have calculated the binding energy of a single dipolar exciton as a function of the interlayer separation $D$, the in-plane electron-hole separation along the $x$ direction, and the tilting parameter $\tau$. Our results show that the exciton binding energy is decreased with increasing interlayer separation and increasing in-plane electron-hole separation in the $x$ direction. In contrast, increasing the tilting parameter enhances the binding energy within the considered parameter range. These dependencies demonstrate that the exciton properties can be controlled by varying the geometrical parameters of the double-layer structure and the electronic band parameters of TSDMs.

\medskip
\par 

We have also investigated the spectrum of collective excitations in a dilute, weakly interacting gas of dipolar excitons. By employing the Bogoliubov approximation, we have obtained the collective excitation spectrum and demonstrated that it becomes linear in the long-wavelength limit. This sound-like dispersion satisfies the Landau criterion for superfluidity, with the critical velocity determined by the sound velocity $c_s$. The resulting expression for $c_s$ shows that the sound velocity is increased with increased exciton concentration and interlayer separation. In contrast, it is decreased with increasing tilting parameter $\tau$ in the parameter range considered. Therefore, both the exciton density and the interlayer separation provide a means for controlling the collective excitation spectrum and the critical velocity for superfluid flow.

\medskip
\par 

Additionally, we have studied the temperature dependence of the  superfluid component of the dipolar exciton gas. Within the  Bogoliubov mean-field description, we have calculated the normal component density using the Bose-Einstein distribution of collective quasiparticles. We have defined the mean-field critical temperature $T_c$ as the temperature at which the normal component density becomes equal to the total exciton density, so that the superfluid component vanishes. Our results show that the mean-field critical  temperature is increased with increasing exciton concentration and interlayer separation. This behavior indicates that the interlayer distance and exciton density are important parameters for controlling the temperature range in which superfluid behavior can occur in the considered system.

\medskip
\par  

It is important to emphasize that the critical temperature obtained in this work is a mean-field estimate based on the Bogoliubov description of the weakly interacting exciton gas. In particular, our calculation does not employ the Berezinskii-Kosterlitz Thouless (BKT) criterion ~\cite{Kosterlitz1,Kosterlitz2}. The effects of long-wavelength phase fluctuations, which are especially important in low-dimensional systems, are not explicitly included in the  present approach. Their investigation, together with finite-size and finite-temperature effects, would provide a useful extension of the present study.

\medskip
\par  

It is known that the quantum fluctuations in 1D systems destroy the long-range order ~\cite{77,78}. However, according to Ref.~\cite{77}, the lack of long-range order does not forbid the formation of 1D superfluids. Such superfluids are characterized by a finite lifetime, but, in most cases, the lifetime of the superfluids is relatively long~\cite{77}. Superfluidity in 1D systems was observed in several experiments~\cite{79,80,81}. As it follows from Refs.~\cite{82,83}, a 1D  superfluid can exist even in the presence of impurities in the system. In these systems, the influence of impurities increases the concentration of  the normal component and does not destroy superfluidity~\cite{82,83}. According to the aforementioned reasons, our  system, considered in this paper, is a good candidate for experiments on the 1D superfluidity of dark dipolar excitons in the double layers of 2D materials.

\medskip
\par

In conclusion, our results establish a theoretical framework for investigating the collective properties and one-dimensional  superfluidity of dark dipolar excitons in double-layer tilted semi-Dirac materials. The strong anisotropy of the electronic dispersion, the momentum-space separation of the band extrema, and the tunability of the interlayer Coulomb interaction make these systems an interesting platform for exploring long-lived dipolar excitons and their collective quantum behavior. Our findings demonstrate that the exciton binding energy, sound velocity, and mean-field critical temperature can be controlled through the interlayer separation, exciton concentration, and tilting parameter. These results may motivate further theoretical and experimental investigations of superfluid excitons in anisotropic two-dimensional 
materials. 

\medskip
\par

\begin{acknowledgements}
Authors used ChatGPT(Open AI) to improve grammar and assist with text editing.
\end{acknowledgements}

\end{document}